\documentclass[twocolumn,resetfootnote]{aastex701}
\usepackage{xspace}

\newcommand{\psr}{PSR J0614$+$2229\xspace}
\begin{document}

\title{The pulsar PSR J0614+2229 was born with a tiny natal kick}

\author[orcid=0000-0001-6331-112X]{Geoffrey Mo}
\affiliation{The Observatories of the Carnegie Institution for Science, 813 Santa Barbara St., Pasadena, CA 91101, USA}
\affiliation{Department of Astronomy, California Institute of Technology, 1200 E. California Blvd., Pasadena, CA 91125, USA}
% \correspondingauthor{Geoffrey Mo}
\email[show]{gmo@carnegiescience.edu}  

\author[orcid=0000-0001-9434-3837]{Adam T. Deller}
\affiliation{Centre for Astrophysics and Supercomputing, Swinburne University of Technology, Post Office Box 218, Hawthorn, VIC 3122, Australia}
\affiliation{ARC Centre of Excellence for Gravitational Wave Discovery (OzGrav), Hawthorn, VIC 3122, Australia}
\email{adeller@swin.edu.au} 

\author[orcid=0000-0002-6871-1752]{Kareem El-Badry}
\affiliation{Department of Astronomy, California Institute of Technology, 1200 E. California Blvd., Pasadena, CA 91125, USA}
\email{kelbadry@caltech.edu}

\author[orcid=0000-0002-1715-1257]{Madeleine McKenzie}
\affiliation{The Observatories of the Carnegie Institution for Science, 813 Santa Barbara St., Pasadena, CA 91101, USA}
\email{mmckenzie@carnegiescience.edu}

\author[orcid=0000-0001-6806-0673]{Anthony L. Piro}
\affiliation{The Observatories of the Carnegie Institution for Science, 813 Santa Barbara St., Pasadena, CA 91101, USA}
\email{piro@carnegiescience.edu}

\author[orcid=0000-0003-1247-9349]{Cheyanne Shariat}
\affiliation{Department of Astronomy, California Institute of Technology, 1200 E. California Blvd., Pasadena, CA 91125, USA}
\email{cshariat@caltech.edu}

\begin{abstract}
Most isolated neutron stars are born with large kicks of hundreds of km\,s$^{-1}$, but neutron stars in globular clusters and binaries demonstrate that some must receive weaker kicks.
These have generally been difficult to measure since the velocities of the neutron star progenitors are usually unknown.
Using Gaia Data Release 4 and archival Very Long Baseline Array astrometry, we show that the young ($\approx90{,}000$\,yr) pulsar \psr remains in its birth open cluster, Kronberger 12, and was thus born with a tiny natal kick, with 95\% limits of $< 3.0$\,km\,s$^{-1}$ (transverse) and $< 8.8$\,km\,s$^{-1}$ (3D, using a published kick distribution as a prior).
To our knowledge, this is the tightest upper limit on the natal kick of an isolated neutron star.
It is in tension with the $\approx10\text{--}50$\,km\,s$^{-1}$ kick floor from asymmetric neutrino emission suggested by supernova simulations, even for electron-capture supernovae.
We constrain Kronberger 12's age to 30--250\,Myr, and find that at $\lesssim 40$\,Myr, \psr could have formed from an $\approx8$--9.5\,M$_\odot$ single star, possibly in an electron-capture supernova.
At older cluster ages, binary evolution is required, and the lack of a close companion suggests that \psr's progenitor was the product of a merger of two intermediate-mass stars or white dwarfs.

\end{abstract}


\section{Introduction} 
Pulsars contain the most extreme matter in the universe \citep{2010Natur.467.1081D} and have been used to confirm the existence of gravitational radiation \citep{1982ApJ...253..908T}, discover the first exoplanets \citep{1992Natur.355..145W}, and detect the nanohertz gravitational-wave background \citep{2023ApJ...951L...8A}.
But how they are born remains uncertain: which massive stars produce them, and the details of the core collapse, are still open questions.
One of the few observational probes of this process is the natal kick that is imparted to the neutron star at its birth.

Isolated pulsars typically have velocities of hundreds of km\,s$^{-1}$ \citep{2005MNRAS.360..974H, 2020MNRAS.494.3663I, 2025ApJ...989L...8D}, with \citet{2021ApJ...920L..37W} finding that only $5\pm2\%$ of isolated radio pulsars have transverse velocities below 50\,km\,s$^{-1}$.
But not all neutron stars are born with large kicks---globular clusters host considerable numbers of pulsars that violent kicks would have ejected, and neutron stars in wide Gaia and Be star binaries require weaker natal kicks \citep[e.g.,][]{2002ApJ...573..283P, 2002ApJ...574..364P, 2008MNRAS.386..553I, 2021ApJ...920L..37W, 2024OJAp....7E..58E, 2026PASP..138l4204S}.
Combining these populations, \citet{2026PASP..138l4204S} find a bimodal kick distribution, where the low-velocity component represents $\approx13\%$ of neutron star births and has a median of only $6.5^{+5.9}_{-2.7}$\,km\,s$^{-1}$.

These small kicks are generally difficult to measure for isolated pulsars, since the velocities of their progenitors are unknown.
Association of a neutron star with its birth environment solves this problem, and can sometimes provide an estimate of the progenitor's mass.
This has been used to demonstrate that some magnetars come from high-mass stars \citep{2006ApJ...636L..41M} and that some get ejected from their birth clusters at high velocities \citep[$>100$\,km\,s$^{-1}$;][]{2012ApJ...761...76T}.
\citet{2026A&A...708A.234F} studied high-mass X-ray binaries in open clusters, finding some systems with very small velocities (few km\,s$^{-1}$) relative to their hosts.
Using Gaia DR4, \citet{2026arXiv261235671M} traced two pulsar--Be star binaries back to their likely birth regions, finding that they are moving away from their birthplaces at projected velocities of $\approx30$\,km\,s$^{-1}$.
In these neutron star--massive star binaries, the natal kicks could have been considerably larger since the momentum is shared with a much more massive companion.
\citet{2025ApJ...993L..16Z} performed a search for pulsars in Gaia Data Release 3 (DR3) open clusters from \citet{2024A&A...686A..42H}, but that catalog did not include Kronberger 12, the cluster we discuss here.

In this work, we use Gaia Data Release 4 (DR4) astrometry \citep{2016A&A...595A...1G, 2026arXiv261206191G} to show that the young pulsar \psr (B0611$+$22; \citealt{1972Natur.240..229D}) is still in its birth cluster, and hence was born with an unusually small natal kick of $< 3.0$\,km\,s$^{-1}$ in projection and $< 8.8$\,km\,s$^{-1}$ in 3D (both 95\%).
To our knowledge, this is the first effectively isolated radio pulsar shown by astrometry to still reside in its birth open cluster.
\psr has a spin period of $P = 335$\,ms and a period derivative of $\dot{P} = 5.94\times10^{-14}$\,s\,s$^{-1}$; its characteristic spin-down age is $P/2\dot{P}\approx 89{,}000$\,yr \citep{2005AJ....129.1993M}. 
Its proper motion and parallax were measured by \citet{2019ApJ...875..100D} using the Very Long Baseline Array (VLBA) as part of the PSR$\pi$ survey.
In Section~\ref{sec:cluster_assoc} we present \psr's association with the open cluster Kronberger 12.
We describe the cluster's properties in Section~\ref{sec:kron}.
Section~\ref{sec:formation} discusses \psr's natal kick, progenitor, and possible bound companion, and we conclude in Section~\ref{sec:discussion}.

\section{Gaia association with \psr} 
\label{sec:cluster_assoc}

\begin{figure*}
    \centering
    \includegraphics[width=1\linewidth]{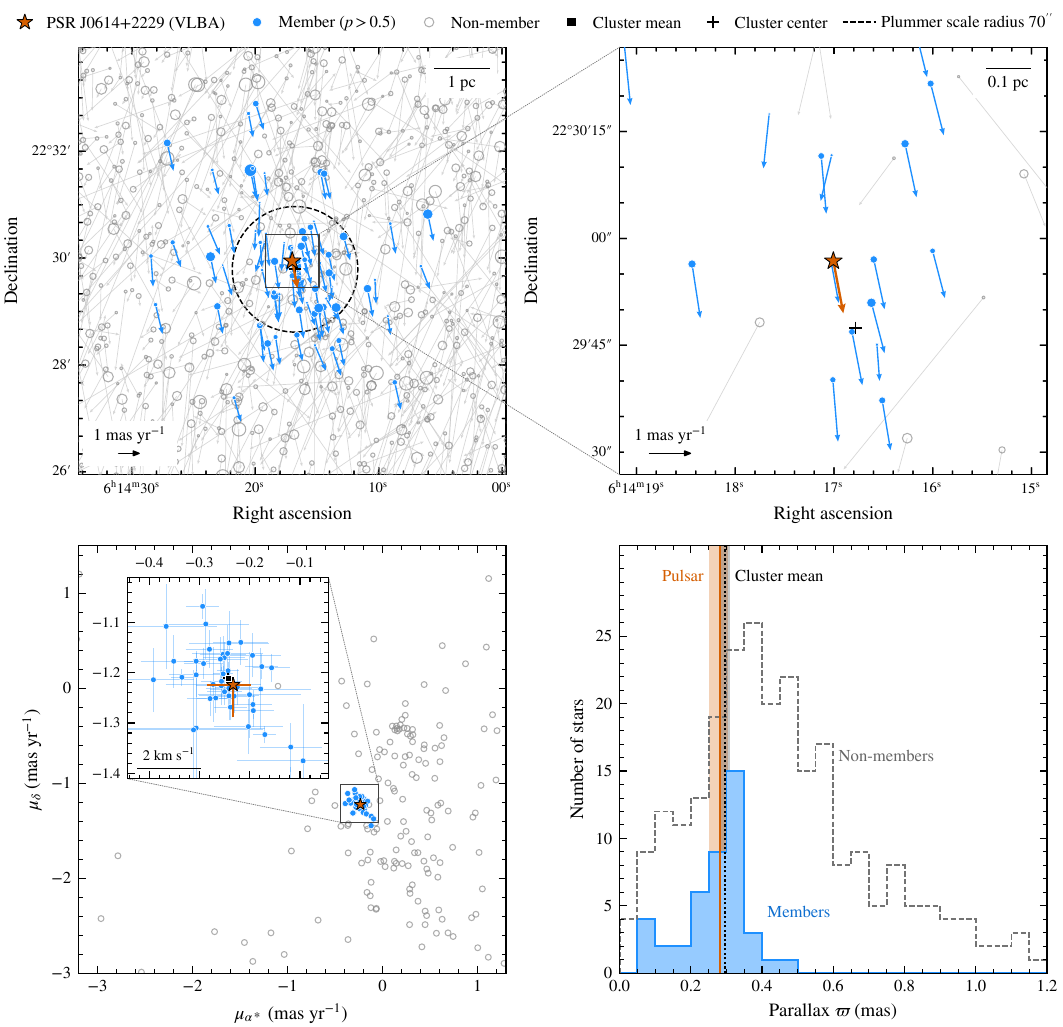}
    \caption{Astrometry of \psr and its cluster, Kronberger 12.
    \textit{Top:} Sky position, with each star's proper motion as arrows. Likely cluster members ($p > 0.5$) are shown in blue, with non-members in the open gray markers. \psr is shown as the vermilion star. The dashed circle and the cross indicate the cluster's Plummer scale radius and its center. The left panel spans $8\arcmin \times 8\arcmin$, while the right panel is a cutout on the central arcminute of the cluster. Each star's marker is scaled to its $G$ magnitude.
    \textit{Bottom left:} Proper motions from Gaia (stars) and VLBA (pulsar), with a zoomed-in inset. The black square shows the cluster proper motion mean.
    \textit{Bottom right:} Parallax distributions of cluster members (blue) and non-members (dashed). The vertical lines and shaded bands show the parallaxes of \psr (solid) and the cluster mean (dotted) with their 1$\sigma$ uncertainties.
    For clarity, the bottom panels only include stars within 4\arcmin\ of \psr with parallax uncertainties under 0.25\,mas (43 of the 72 members).
    }
    \label{fig:propermotion}
\end{figure*}

To search for new optical counterparts to pulsars, we cross-matched the Australia Telescope National Facility pulsar catalog \citep{2005AJ....129.1993M} with the Gaia DR4 source catalog. 
We focused on pulsars with Gaia-independent proper motions (from timing or very-long-baseline interferometry; VLBI), comparing parallaxes where available, and discarded pulsars known to be in globular clusters.
Our cross-match recovered several known companions, such as PSR J0437$-$4715 \citep{1993ApJ...411L..83B, 1993Natur.364..603B, 1993A&A...276..382D}, PSR J1959$+$2048 \citep{1988Natur.334..504K, 1988Natur.334..686F}, and PSR J1302$-$6350 \citep{1992ApJ...387L..37J}. 

We uncovered one promising previously unknown association: \psr, which has a proper motion and parallax (Table~\ref{tab:properties}) consistent with a star only 0.4\arcsec\ away (discussed further in Section~\ref{sec:companion}).
Upon further inspection, we found that there was a group of nearby stars with similar proper motions and parallax measurements (Figure~\ref{fig:propermotion}).
This is the open cluster Kronberger 12 \citep{2006A&A...447..921K}, which we discuss further in Section~\ref{sec:kron}.
\psr is 9.9\arcsec\ from the center of Kronberger 12, with a proper motion that differs by 0.3\,km\,s$^{-1}$ (0.89$\sigma$) and a parallax that differs by 0.013\,mas (0.5$\sigma$; Figure~\ref{fig:propermotion}).

To assess the significance of this association, we ran a cluster-specific search on a subset of pulsars.
We selected pulsars with distance estimates in two groups, excluding those in globular clusters: (a) pulsars with proper motion uncertainties $< 1$\,mas\,yr$^{-1}$ in both coordinates, and (b) young (characteristic age $<1$\,Myr), non-recycled (spin period $>30$\,ms) pulsars.
This resulted in 676 pulsars. 
Around each, we fit the Gaia DR4 stars within 4\arcmin\ as a mix of field stars (modeled from stars 4\arcmin--20\arcmin\ away) and a concentrated group with a shared proper motion and parallax.
Since chance clumps of stars can resemble real clusters, we ran the same search at 32 comparison positions 8\arcmin--16\arcmin\ away.
Only groups around pulsars that were more significant than all 32 comparison positions were kept.
If a group had at least 10 members, a Plummer radius below 3\,pc, and an internal proper-motion spread below 0.5\,mas\,yr$^{-1}$, we considered it to be cluster-like.
Besides \psr, cluster-like groups occurred near 6 of the 675 searched pulsars (0.9\%). 
Treating all of these as chance coincidences, we take 0.9\% as the probability that a cluster-like group is found near a pulsar.

We then tested how often an unrelated star matches \psr's proper motion and parallax as well as Kronberger 12 does.
Within 15\arcmin\ of the pulsar, we find 1241 well-measured\footnote{$G<19$, parallax and proper-motion uncertainties below 0.1\,mas and 0.1\,mas\,yr$^{-1}$.} non-member stars, with proper motions within $\pm3$\,mas\,yr$^{-1}$ of \psr.
Treating each of those as if it were a cluster measured as precisely as Kronberger 12, we find that none matches as closely.
The chance that a random field contains a cluster-like group matching the pulsar this closely is therefore $\lesssim 0.009/1241 \approx 7\times10^{-6}$, or $\lesssim 5\times10^{-3}$ accounting for the 676 pulsars searched.

\psr was discovered in 1972 and was originally thought to be associated with the supernova remnant IC 443 \citep{1972Natur.240..229D}, though their ages \citep{1974ApJ...191L..67W, 1977MNRAS.179...55P}, distances \citep{2003A&A...408..545W, 2017MNRAS.472...51A, 2019MNRAS.488.3129Y}, and proper motions \citep{2023A&A...680A..83C} were later found to be inconsistent.
Using this Gaia association, we thus consider Kronberger 12 to be the likely birth cluster of \psr.

\section{The cluster: Kronberger 12}
\label{sec:kron}

\begin{deluxetable}{lcc}
\tabletypesize{\small}
\tablewidth{\columnwidth}
\tablecaption{Properties of PSR J0614+2229 and its host cluster, Kronberger 12.\label{tab:properties}}
\tablehead{\colhead{Quantity} & \colhead{Pulsar} & \colhead{Cluster}}
\startdata
$\alpha_{\rm ICRS}$ & $06^{\rm h}14^{\rm m}17\fs006$ & $06^{\rm h}14^{\rm m}16\fs78$ \\
$\delta_{\rm ICRS}$ & $+22\arcdeg29\arcmin56\farcs85$ & $+22\arcdeg29\arcmin47\farcs4$ \\
$\mu_{\alpha*}$ (mas yr$^{-1}$) & $-0.233^{+0.036}_{-0.053}$ & $-0.243\pm0.011$ \\
$\mu_{\delta}$ (mas yr$^{-1}$) & $-1.224^{+0.011}_{-0.065}$ & $-1.211\pm0.010$ \\
$\varpi$ (mas) & $0.282^{+0.022}_{-0.031}$ & $0.295\pm0.014$ \\
Distance (kpc) & $3.55^{+0.44}_{-0.26}$ & $3.39^{+0.17}_{-0.16}$ \\
Age & 89\,kyr & 30--250\,Myr \\
Members ($p>0.5$) & \nodata & 72 \\
Plummer radius $a$ (pc) & \nodata & $1.16^{+0.17}_{-0.14}$ \\
$\sigma_{\rm int}$ (km s$^{-1}$) & \nodata & $0.74^{+0.26}_{-0.29}$ \\
RV (km s$^{-1}$) & \nodata & $31.6\pm7.9$ \\
Stellar mass (M$_\odot$) & \nodata & 256 \\
$v_{\rm esc}$ (km s$^{-1}$) & \nodata & 1.4 \\
\hline
\multicolumn{3}{l}{\textit{Pulsar relative to the cluster}} \\
Offset from center & \multicolumn{2}{c}{9.9\arcsec\ (0.16\,pc)} \\
Transverse kick (km s$^{-1}$) & \multicolumn{2}{c}{$<3.0$ (95\%)} \\
3D kick (km s$^{-1}$) & \multicolumn{2}{c}{$<8.8$ (95\%)}
\enddata
\tablecomments{The pulsar astrometry is from VLBI measurements \citep[68\% intervals, positions at MJD 56000;][]{2019ApJ...875..100D}.
The cluster center is at epoch J2017.5 and the parallax uncertainty includes a 0.010\,mas systematic term.
Distances are from inverse parallaxes.}
\end{deluxetable}

\subsection{Significance as a cluster}

Kronberger 12 was discovered by \citet{2006A&A...447..921K} through visual inspection of Digitized Sky Survey (DSS) and 2MASS imaging.\footnote{Kronberger 12 is also known as DSH~J0614.2$+$2229, MWSC~808, and CWNU 2156.}
It has since been studied with 2MASS data by \citet{2009Ap&SS.323..383T}, \citet{2011AcA....61..231B}, and \citet{2013A&A...558A..53K}, with H$\alpha$ observations by \citet{2018AJ....155...91Y}, and subsequently with Gaia by \citet{2023ApJS..264....8H} and \citet{2026AJ....171...24D}.

\citet{2023ApJS..264....8H} rediscovered Kronberger 12 (as CWNU~2156) using Gaia Early DR3 stars brighter than $G = 18$.
Kronberger 12 is not in the \citet{2023A&A...673A.114H} catalog, which is based on Gaia DR3, but it is recovered in their new catalog based on Gaia DR4 \citep{2026arXiv261239517H}, with a significance of 7.9$\sigma$ and a proper motion and distance consistent with what we find.

\subsection{Membership}
\label{sec:membership}

\begin{figure}
    \centering
    \includegraphics[width=1\linewidth]{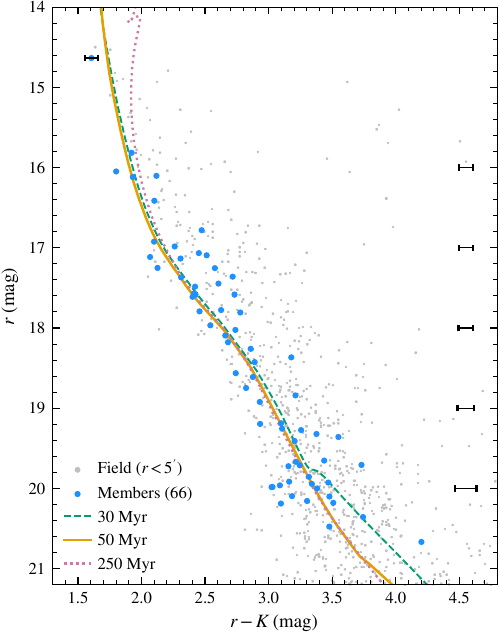}
    \caption{Kronberger 12 color-magnitude diagram from Pan-STARRS1 $r$ (AB) and UKIDSS $K$ (Vega) photometry. Likely ($p>0.5$) cluster members are shown as the blue markers, with field stars (within 5\arcmin) as the smaller gray dots. Representative errors are shown on the right, with the B star's error directly shown. Six of the 72 members are omitted since they are blended with close neighbors. Overlaid are reddened MIST isochrones at 30, 50, and 250\,Myr, with our reference 50\,Myr in the solid orange line.}
    \label{fig:cmd}
\end{figure}

We determine membership in Kronberger 12 by considering the 568 stars within 4\arcmin\ of \psr with $G < 20.5$, RUWE (renormalized unit weight error) $< 1.4$, and that have a full astrometric solution in Gaia DR4 (to ensure astrometric data quality).\footnote{Of the 568 stars, 22 have no RUWE value since they are solved with close neighbors or with non-single-star solutions; we keep these in our sample.}
We apply the DR4 bias estimates to the parallax measurements \citep{2026A&A_Lindegren_DR4plxbias}, using the median correction for stars of the same $G$ where the estimate is missing.
All 568 stars are then fit simultaneously with a two-component model consisting of the cluster and a uniform stellar field.
The cluster is modeled as a Plummer surface-density profile \citep{1911MNRAS..71..460P} with a common proper motion and parallax, with eight free parameters: Plummer radius $a$, cluster fraction, central R.A. $\alpha$ and decl. $\delta$, mean proper motion $\mu_{\alpha*}$ and $\mu_{\delta}$, parallax $\varpi$, and the intrinsic proper-motion dispersion $\sigma_{\rm int}$.
The non-cluster field component is uniform on the sky, with proper motion and parallax distributions measured from an annulus spanning 4\arcmin--30\arcmin\ around the pulsar.
We then determine the cluster membership probability $p$ for each star by taking the fraction of its likelihood contributed by the cluster component of the best-fit model (Table~\ref{tab:properties}).
We take the 72 stars with $p > 0.5$ as Kronberger 12's members, 44 of which have $p>0.9$.
Their summed probabilities imply that about 8 of the 72 are probably contaminant field stars.
Our cluster members and their properties are listed in Appendix~\ref{app:members}.

We show the Gaia DR4 positions and proper motions of our likely member stars in Figure~\ref{fig:propermotion}, with the Kronberger 12 Plummer radius indicated (top) and the proper motions and parallaxes of the well-measured members (bottom).
Figure~\ref{fig:cmd} shows a color-magnitude diagram for Kronberger 12 from Pan-STARRS1 $r$ \citep{2016arXiv161205560C} and UKIDSS $K$ \citep{2007MNRAS.379.1599L, 2008MNRAS.391..136L} photometry.\footnote{These bands provide a longer lever arm on color compared to only Gaia or Pan-STARRS1 photometry, and avoid the bluest colors, which are most affected by extinction.}
Our membership selection only uses astrometry; thus the single narrow sequence formed by our members on the color-magnitude diagram serves as an independent test.

\subsection{Spectra of member stars}
\label{sec:spectra}

\begin{deluxetable*}{lcccllccc}
\tablecaption{Kronberger 12 members with archival optical spectra.\label{tab:spectra}}
\tablehead{\colhead{Gaia DR4 ID} & \colhead{$G$} & \colhead{$G_{\rm BP}-G_{\rm RP}$} & \colhead{Membership probability} & \colhead{Survey} & \colhead{Date} & \colhead{Type} & \colhead{S/N} & \colhead{RV} \\
 & \colhead{(mag)} & \colhead{(mag)} & & & & & & \colhead{(km s$^{-1}$)}}
\startdata
3376991158303480960 & 14.65 & 0.96 & 0.99 & LAMOST & 2018-12-04 & B6--7\,V & 66 & $29.4\pm7.8$ \\
3376990539827408256 & 16.09 & 1.20 & 1.00 & SDSS-V & 2024-10-03 & A & 24 & $38\pm16$ \\
3376990849064348800 & 16.74 & 1.39 & 0.96 & LAMOST & 2014-12-17 & A & 21 & $32\pm18$ \\
3376990741688184704 & 17.09 & 1.21 & 1.00 & LAMOST & 2022-11-17 & A & 28 & $12\pm26$ \\
3376990741688176384 & 19.67 & 1.79 & 0.97 & SDSS-V & 2024-10-02 & G/K & 2 & $49\pm22$
\enddata
\tablecomments{S/N is the median per pixel over 4000--8000\,\AA. RVs are heliocentric, from template fits. Their uncertainties exclude a common zero-point uncertainty of 5\,km\,s$^{-1}$, which is included in the cluster RV.}
\end{deluxetable*}

Five of the high-probability ($p > 0.9$) member stars have been observed by the spectroscopic surveys LAMOST \citep{2012RAA....12..723Z} and SDSS-V \citep{2026AJ....171...52K, 2026arXiv260726149S}:  the star nearest \psr, the brightest cluster member, and three A stars.
All five stars have a single epoch of $R\approx2000$ optical spectroscopy.
The observations are summarized in Table~\ref{tab:spectra}.

The star nearest \psr (0.4\arcsec{} separation; Gaia DR4 3376990741688176384) was observed by SDSS-V BOSS, though at $G = 19.7$ the signal-to-noise ratio (S/N) is low. 
It is a main sequence G/K-type star, with no signs of H$\alpha$ emission (we discuss this star further in Section~\ref{sec:companion}). 
The main-sequence B star ($G=14.7$; Gaia DR4 3376991158303480960; in LAMOST) is the brightest and most massive star in the cluster.\footnote{This star is favored by one of the Gaia DR4 variability classifiers to be an ellipsoidal variable. Gaia and Zwicky Transient Facility \citep{2019PASP..131a8002B, 2019PASP..131a8003M} photometry show variation  over a 4.6\,d period with semi-amplitude $\approx 1.8\%$. Ellipsoidal modulation happens twice per orbit, but a 9.2\,d orbit would be too wide to produce such a large modulation, so the variability is more likely rotational modulation from stellar spots.}
At the $\log{g}=4.2$ that is expected from the star's luminosity, the Balmer lines suggest $T_{\rm eff} \approx 16{,}500\pm500$\,K, while the He\,I lines prefer a cooler $T_{\rm eff} \approx 13{,}500\pm500$\,K.
We adopt $T_{\rm eff} \approx 14{,}000\pm1000$\,K as a conservative choice since we use it later (Section~\ref{sec:age}) to constrain the cluster age, and a hotter star would imply a younger cluster.
Depending on the temperature, the star's mass is $\approx3.7\text{--}4.4$\,M$_\odot$.
The three A stars range from $G=16.1\text{--}17.1$ (Gaia DR4 3376990539827408256 in SDSS-V, Gaia DR4 3376990849064348800 in LAMOST, Gaia DR4 3376990741688184704 in LAMOST) and all appear to be normal A-type main sequence stars, though Gaia DR4 3376990539827408256 and Gaia DR4 3376990849064348800 could be binaries by virtue of being $\approx0.9$\,mag above the main sequence.

We fit each star's radial velocity (RV) using a BOSZ synthetic spectrum \citep{2017AJ....153..234B}.
We then use an inverse-variance mean and include a 5\,km\,s$^{-1}$ error to account for systematics and zero-point uncertainties \citep{2018A&A...620A..76A, 2024ApJ...963...17A, 2026ApJS..284...76Z}, and find that the RV of the cluster is $31.6 \pm 7.9$\,km\,s$^{-1}$.\footnote{\citet{2026AJ....171...24D} list a cluster RV of $28.8 \pm 0.6$\,km\,s$^{-1}$ based on two Gaia DR3 stars, but these are likely not members in our analysis; none of our 72 cluster members has an RV in either DR3 or DR4.}

\subsection{Age}
\label{sec:age}

We constrain the age of Kronberger 12 by testing MESA Isochrones \& Stellar Tracks isochrones \citep[MIST;][]{2016ApJS..222....8D, 2016ApJ...823..102C} against the data, using the spectra mentioned above and photometry from Pan-STARRS1 and UKIDSS. 
Based on the Galactic metallicity gradient \citep{2021MNRAS.503.3279S, 2026AJ....171...91O} at Kronberger 12's Galactocentric radius of $R\approx 11.5$\,kpc, we adopt $\text{[Fe/H]}=-0.25$.
The distance modulus $\mu = 12.65 \pm 0.10$ is set from our measurement of the cluster parallax.\footnote{We neglect the Lutz--Kelker bias \citep{1973PASP...85..573L} when converting parallaxes to distances since it is $\lesssim1\%$ for the cluster and $\lesssim4\%$ for the pulsar.}
Figure~\ref{fig:cmd} shows the $r-K$ color-magnitude diagram for Kronberger 12, with reddened MIST isochrones at 30, 50, and 250\,Myr overlaid. 

The lower limit on the cluster age is driven by the pre-main-sequence turn-on: in a cluster younger than $\approx35\text{--}40$\,Myr, members with mass $\approx0.80\text{--}1.1$\,M$_\odot$ ($G \approx 18.8\text{--}20.5$) would still be contracting, placing them above the main sequence.
We test ages from 22 to 316\,Myr ($\log{t} = 7.35\text{--}8.50$), in 0.05\,dex steps.
At each age, we fit for the extinction $A_0$ from the 34 bright ($G < 18.5$) cluster members, which lie on or near the main sequence at each of the ages considered ($A_0 \approx 2.6\text{--}2.7$\,mag depending on age).
To prevent unresolved binaries, which sit redward of the main sequence, from significantly affecting the fit, we cap each star's contribution to $\chi^2$ at 3$\sigma$.
In all cases, we use the extinction curve of \citet{2023ApJ...950...86G} with $R_V = 3.1$.
We then measure the median $r-K$ color offset of the 29 cluster members with $G > 18.8$ from the reddened isochrone at their $r$ magnitudes; at these younger ages, these stars would still be contracting onto the main sequence.
We estimate the uncertainty on the median offset by bootstrapping 4000 draws, each of which resamples both sets of stars, draws a distance modulus $\mu$ from its uncertainty, and refits $A_0$.
A trial age is excluded if the 95\% interval of the median offset lies entirely blueward of the reddened isochrone.
The youngest allowed age is 31.6\,Myr while 28\,Myr and younger are excluded; given the grid spacing we take 30\,Myr as our lower limit.

The age upper limit is set by the main-sequence B star, which we find to have $T_{\rm eff} = 14{,}000 \pm 1000$\,K from our spectroscopic fit above (Section~\ref{sec:spectra}).
In a MIST 250\,Myr isochrone, the hottest main-sequence star is at $T_{\rm eff} \approx 12{,}000$\,K, so we exclude ages older than 250\,Myr at $\approx2\sigma$.
We note that this upper limit is derived solely from the B star; if it is not a single star that formed with the cluster (e.g., a merger remnant) then the cluster could be older.
Our age constraint on Kronberger 12 is thus 30--250\,Myr.
We take 50\,Myr as a representative age, as shown in Figure~\ref{fig:cmd}.

These lower limit is overall insensitive to our main assumptions, while the upper limit depends on the B star's temperature.
If we take the B star to have $T_{\rm eff} =16{,}500\pm500$\,K, as preferred by the Balmer lines in our spectrum fit (Section~\ref{sec:spectra}), the upper limit shrinks to $\approx100$\,Myr.
At solar metallicity, the lower limit remains $\approx30$\,Myr and the upper limit decreases to $\approx200$\,Myr.
Using only high-probability cluster members ($p>0.9$), the lower limit decreases by only one grid step to 28\,Myr, and the upper limit stays unchanged since the B star has $p=0.99$.

Published ages for Kronberger 12 are largely based on stars brighter than $G\approx18$ and tend to skew older, with ages ranging from 22--790\,Myr \citep{2009Ap&SS.323..383T, 2011AcA....61..231B, 2013A&A...558A..53K, 2023ApJS..264....8H, 2026AJ....171...24D}. 
These stars lie on the main sequence at all the ages we consider and thus only weakly constrain the age.

We also attempted to measure the cluster age using gyrochronology, but the FGK members for which this method is most effective ($G \approx 19$--20.5) are too faint for Zwicky Transient Facility photometry to detect the few-percent modulation expected from spotted young stars \citep{2016AJ....152..113R}, and the Gaia DR4 epoch photometry, with $\approx30$ visits per star, is too sparse to provide reliable periods.

\subsection{Mass and escape velocity}
\label{sec:mass}
We estimate the stellar mass from members brighter than $G = 19.5$ (1.00\,M$_\odot$ on our adopted 50\,Myr MIST isochrone), the faintest limit where all members lie on the main sequence.
Their summed membership probability, corrected for the 8\% of the Plummer profile outside our 4\arcmin\ fit radius, corresponds to 52 stars between 1.00\,M$_\odot$ and the turnoff mass (6.9\,M$_\odot$ at 50\,Myr). 
Normalizing a \citet{2001MNRAS.322..231K} initial mass function (IMF) to this count, we find a present-day stellar mass of 256\,M$_\odot$. 
Based on this IMF, we predict $\approx4$ stars more massive than the B star should still be alive at 50\,Myr; the probability of finding zero is $\approx2\%$.\footnote{Two stars brighter than our B star are excluded from our selection because they fail the $\text{RUWE}<1.4$ cut, but they are not members since their proper motions are inconsistent with the cluster by more than 7\,mas\,yr$^{-1}$.}
This could be a statistical fluctuation in this low-mass cluster, or it could be evidence for an older cluster (which would require a non-single-star progenitor; Section~\ref{sec:progenitor}): at 250\,Myr, the chance is $\approx 8\%$.
Across our allowed age range of 30--250\,Myr, the mass changes by less than 3\%.
Using a Plummer profile, Kronberger 12's escape velocity is then $v_{\rm esc} = (2GM/a)^{1/2} = 1.4$\,km\,s$^{-1}$ where $a = 1.16$\,pc is the Plummer radius.

\section{The formation of \psr}
\label{sec:formation}

\begin{figure*}
    \centering
    \includegraphics[width=1\linewidth]{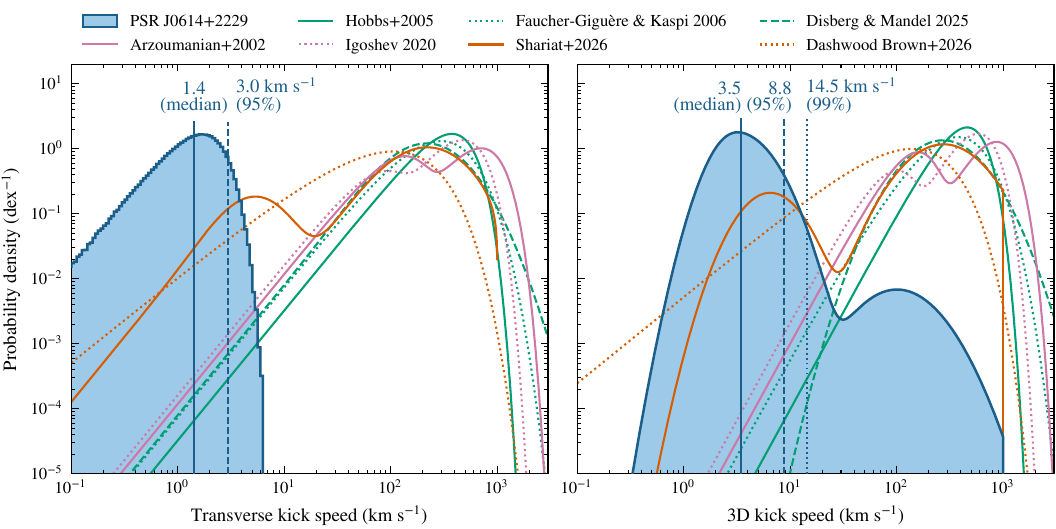}
    \caption{Constraints on the kick of \psr. \textit{Left:} The transverse natal kick speed distribution is shown in the blue histogram, with the median and 95\% kick speeds indicated. 
    \textit{Right:} The posterior distribution of allowed 3D kick speeds, assuming isotropic kick directions and adopting the best-fit distribution from \citet{2026PASP..138l4204S} as the prior (solid vermilion line), with the median and the 95\% and 99\% upper limits shown. The bump near 100\,km\,s$^{-1}$ corresponds to large kicks directed nearly along our line of sight.
    In both panels we show neutron star kick distributions from the literature for comparison (projected to 2D in the left panel, assuming isotropic directions); green distributions are from isolated pulsars described with one mode, purple from isolated pulsars with two modes, and vermilion from distributions derived from samples containing binaries (see Section~\ref{sec:kick} for details). Our measurements place the natal kick of \psr in the extreme low-speed tail of most of the published distributions.}
    \label{fig:kick}
\end{figure*}

\subsection{Constraints on the natal kick}
\label{sec:kick}
As mentioned in Section~\ref{sec:cluster_assoc}, \psr and Kronberger 12 have very similar proper motions and parallaxes, agreeing to within 1$\sigma$.
The pulsar's proper motion differs from that of the cluster mean by $+0.010$ and $-0.013$\,mas\,yr$^{-1}$ in R.A. and decl., respectively (inset of Figure~\ref{fig:propermotion}), corresponding to 0.26\,km\,s$^{-1}$ at the cluster's 3.39\,kpc distance.

We define \psr's natal kick velocity as the pulsar's velocity relative to its progenitor, and assume that the progenitor moved according to the cluster's internal velocity dispersion $\sigma_{\rm int}=0.74$\,km\,s$^{-1}$ per axis (Table~\ref{tab:properties}).
We then estimate the transverse (2D) velocity relative to the cluster by drawing the progenitor's velocity from $\sigma_{\rm int}$, the pulsar's proper motion from the asymmetric VLBA errors \citep{2019ApJ...875..100D}, and the cluster's mean proper motion from our best-fit $\mu_{\alpha*}$ and $\mu_\delta$ distributions (Table~\ref{tab:properties}), then subtracting the cluster and progenitor velocities from that of the pulsar.
This gives a median transverse speed of 1.4\,km\,s$^{-1}$ with a 95\% limit of 3.0\,km\,s$^{-1}$.

Since we cannot measure a radial velocity for the pulsar to obtain its three-dimensional velocity, we set an upper limit on the 3D kick speed by assuming that the kick direction is isotropic.
For a given kick speed, we compute the likelihood of the observed transverse velocity relative to the cluster, averaging over kick directions and accounting for the progenitor's motion in the cluster and the proper-motion uncertainties.
Because proper motions cannot rule out a kick directed along our line of sight, the 3D limit depends on our choice of prior on the kick speed.
We adopt the best-fit distribution from \citet{2026PASP..138l4204S} as our prior; it is a mixture model of two lognormal distributions (low-kick median 6.5\,km\,s$^{-1}$, high-kick median 276\,km\,s$^{-1}$), with the low-kick component accounting for $\approx13\%$ of kicks.
The resulting posterior on the 3D kick has a median value of 3.5\,km\,s$^{-1}$, with upper limits of 8.8\,km\,s$^{-1}$ (95\%) and 14.5\,km\,s$^{-1}$ (99\%).

We show \psr's transverse kick distribution and the 3D kick posterior in Figure~\ref{fig:kick}, compared to several benchmark published neutron star kick distributions (3D as published, and projected to 2D assuming isotropic directions).
These fall roughly into two groups: those describing isolated pulsars \citep{2002ApJ...568..289A, 2005MNRAS.360..974H, 2006ApJ...643..332F, 2020MNRAS.494.3663I, 2025ApJ...989L...8D} and those including binaries \citep{2026PASP..138l4204S, 2026arXiv261114680D}.
A kick drawn from the isolated pulsar distributions falls below our 3.0\,km\,s$^{-1}$ 95\% transverse speed limit with probability $6\times10^{-5}\text{--}3\times10^{-4}$, compared with $\approx1\text{--}3\times10^{-2}$ for the \citet{2026PASP..138l4204S} and \citet{2026arXiv261114680D} distributions.

Our 3D limit is sensitive to the choice of prior.
The 95\% limit is 12\,km\,s$^{-1}$ for a prior uniform in speed up to 1000\,km\,s$^{-1}$, and 21\,km\,s$^{-1}$ using the \citet{2026arXiv261114680D} distribution.
The distributions derived from isolated pulsar observations predict almost no low kicks, so adopting them as priors favors large kicks that are almost entirely along our line of sight, with 95\% limits between $\approx200$ and $\approx500$\,km\,s$^{-1}$.
The transverse limit is much less sensitive to the choice of prior, with the 95\% limit remaining $\lesssim3.0$\,km\,s$^{-1}$ for all of these choices.

\psr's published uncertainty in $\mu_\delta$ from \citet{2019ApJ...875..100D} is highly asymmetric ($-1.224^{+0.011}_{-0.065}$\,mas yr$^{-1}$) since its bootstrap sample distribution is bimodal (in R.A., $\mu_{\alpha*} = -0.233^{+0.036}_{-0.053}$\,mas yr$^{-1}$ is only mildly asymmetric).
To test whether this affects our results, we repeated our kick analysis by drawing the pulsar proper motion from two distributions: the full set of bootstrap samples from \citet{2019ApJ...875..100D}, and the posterior from a \texttt{sterne} \citep{2023MNRAS.519.4982D} fit to the VLBA data, where the systematics on R.A.\ and on decl.\ are treated separately.
With the bootstrap samples and the \texttt{sterne} posterior, the 95\% transverse limits are 2.9\,km\,s$^{-1}$ and 2.6\,km\,s$^{-1}$, respectively, and the 95\% kick limit in 3D remains 8.8\,km\,s$^{-1}$ in both cases, so our conclusions are robust to this choice.

Previous works such as \citet{2021ApJ...920L..37W} and \citet{2021RAA....21..141Y} have noted \psr's low transverse velocity ($\approx 8$\,km\,s$^{-1}$) relative to the local standard of rest or to nearby Gaia stars, but could not separate the kick from the (previously unknown) velocity of its progenitor.
Kronberger 12 itself moves $\approx 8$\,km\,s$^{-1}$ relative to field stars at a similar distance; thus, by associating \psr's progenitor with Kronberger 12, we can constrain the pulsar's natal kick to below $3.0$\,km\,s$^{-1}$ in projection and $8.8$\,km\,s$^{-1}$ in 3D (both 95\%).

\subsection{The progenitor}
\label{sec:progenitor}

\begin{figure}
    \centering
    \includegraphics[width=1\linewidth]{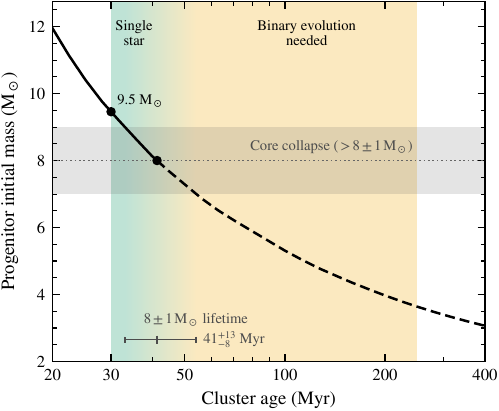}
    \caption{Zero-age main sequence mass of a star that reaches the end of its nuclear-burning lifetime at a given cluster age, from MIST isochrones with $\text{[Fe/H]}=-0.25$. Since \psr is only 90\,kyr old, this is essentially the initial mass of its progenitor if it was a single star that formed with the cluster.
    The dotted line and band at $8\pm1$\,M$_\odot$ show the minimum mass at which a single star can undergo core collapse \citep{2009ARA&A..47...63S}.
    The allowed cluster age range (30--250\,Myr) is shown in shaded colors, with an illustrative gradient in between. 
    Green represents ages young enough for the progenitor to have been a single star, with a maximum mass of 9.5\,M$_\odot$.
    Yellow indicates ages where the cluster is too old for a single star to have recently formed a neutron star, instead requiring binary evolution.
    The bar at the bottom spans the lifetime of an $8\pm1$\,M$_\odot$ star, the oldest cluster age at which \psr could have formed from a single star.}
    \label{fig:age}
\end{figure}

\psr's spin-down age of about 90\,kyr suggests it formed in a supernova $\mathcal{O}(100)$\,kyr ago.
Our age analysis (Section~\ref{sec:age}) shows that Kronberger 12 is between 30 and 250\,Myr old, making the pulsar's age negligible relative to the cluster lifetime.
Assuming that the cluster formed all its stars at roughly the same time,\footnote{Age spreads within young clusters are typically $\lesssim 1$\,Myr \citep{2014prpl.conf..291L}.} \psr's progenitor lifetime was thus effectively the same as the cluster's age today.\footnote{The spin-down age is an approximation that assumes pure magnetic braking and a rapid birth spin, so the true age could vary by a factor of a few; the precise age of \psr does not affect our conclusions.}
In Figure~\ref{fig:age}, we show the initial mass of \psr's progenitor as a function of the cluster age.
Only for the youngest allowed ages ($\lesssim41^{+13}_{-8}$\,Myr) is a single star progenitor allowed (with maximum mass 9.5\,M$_\odot$), since only stars with zero-age main sequence masses of $\gtrsim8\pm1$\,M$_\odot$ can form neutron stars in core-collapse supernovae \citep{2009ARA&A..47...63S}.

If Kronberger 12's age is young enough for a single-star progenitor, \psr's diminutive natal kick in combination with an $\approx8$--9.5\,M$_\odot$ progenitor points to a potential electron-capture supernova origin.
In these supernovae, massive stars produce O-Ne-Mg cores which collapse by electron capture \citep[e.g.,][]{1984ApJ...277..791N}, producing rapid low-energy explosions that are expected to be nearly symmetric. 
They can produce neutron stars that have very small natal kicks \citep{2004ApJ...612.1044P}, with simulations of single-star progenitors showing hydrodynamic kicks of at most a few km\,s$^{-1}$ \citep{2018ApJ...865...61G}.

Beyond single stars, \psr's progenitor could have been in a binary (like most massive stars; \citealt{2017ApJS..230...15M}).
Radio timing of \psr over almost two decades \citep{2010MNRAS.402.1027H} shows no evidence for a close binary companion: a $\gtrsim0.2$\,M$_\odot$ companion in an orbit with a period $\lesssim30$\,yr would almost always produce timing residuals larger than those observed.\footnote{Such a companion would shift the pulse arrival times by hundreds of seconds over the orbit. We simulated randomly oriented orbits over the 18\,yr span and removed the same spin-down terms as \citet{2010MNRAS.402.1027H}, and found that $\approx 97\%$ of orbits would leave residuals more than three times larger than what was observed.}
\psr does have large timing noise \citep{1980ApJ...237..206H, 2010MNRAS.402.1027H}, which could hide a companion in a wider orbit ($\gtrsim100$\,yr), but does not require one.

These timing limits make a stripped supernova progenitor very unlikely: given the tiny kick, only the least massive companions ($\lesssim 1$\,M$_\odot$) would be unbound by the supernova, and any bound companion close enough to have stripped the progenitor would have been detected through pulsar timing.
Accretion-induced collapse of a massive white dwarf \citep[e.g.,][]{1991ApJ...367L..19N, 2019MNRAS.484..698R} is similarly unlikely, since the donor would remain bound in a tight orbit.
If a close binary with a massive companion were broken up in the supernova, \psr would retain its orbital speed ($\gtrsim10$\,km\,s$^{-1}$), greater than our kick limit (unless a larger kick happened to nearly cancel out the orbital motion).
For these reasons, we consider it very unlikely that the progenitor of \psr was in a tight binary at the time of core collapse.
A wide companion is still possible (Section~\ref{sec:companion}), but it would not have affected the progenitor's evolution through mass transfer.

At older cluster ages ($\gtrsim 41^{+13}_{-8}$\,Myr, the lifetime of an $8\pm1$\,M$_\odot$ star), binary evolution is required to explain the delay time.
The merger of two intermediate-mass stars could lead to ``late'' core-collapse supernovae 50--200\,Myr after star formation \citep{2017A&A...601A..29Z}.
Neutron stars can also be produced by the merger of two white dwarfs \citep[e.g.,][]{1985ApJ...297..531N, 2021ApJ...906...53S, 2026ApJ..1007..171K}, with large ranges in possible delay times.
While we are unaware of predictions for kicks from these merger scenarios, a merger naturally explains why \psr appears to be isolated.
The lack of stars more massive than the B star (Section~\ref{sec:mass}) mildly favors these older cluster ages, but does not rule out a single-star origin.

\subsection{A bound companion?}
\label{sec:companion}

The closest cataloged star to \psr, Gaia DR4 3376990741688176384 (hereafter Gaia 6384), is 0.4\arcsec\ away, well outside the VLBA pulsar localization uncertainties ($<10$\,mas).
Any closer main sequence star of mass $\gtrsim1$\,M$_\odot$ would likely have been detected by Gaia, though a white dwarf could remain hidden at orbital periods $\gtrsim30$\,yr. 
Gaia 6384 has a cluster membership probability of 0.97 and has a proper motion consistent with that of the pulsar.
From an archival SDSS-V BOSS spectrum, Gaia 6384 appears to be a normal $\approx1$\,M$_\odot$ G/K-type main sequence star (Section~\ref{sec:spectra}).

At this separation, the chance alignment probability based on the surface density of our Plummer profile fit is 0.24\%.
If we assume \psr and Gaia 6384 are at the same distance, their 0.4\arcsec\ angular separation implies a projected separation of $\approx 1400$\,AU.
The orbital period, if \psr and Gaia 6384 were bound, would be $\gtrsim30{,}000$\,yr, with an orbital velocity of $\lesssim1.2$\,km\,s$^{-1}$.
Naturally, if they are not at the same distance, \psr and Gaia 6384 would be separated by an even larger distance radially.
More proper motion data could potentially determine that \psr and Gaia 6384 are \textit{not} bound, but it would be difficult to confirm that they \textit{are} bound.

The low chance coincidence probability does not itself imply the pair is bound, given that few wide companions would survive the supernova.
If the system is bound, however, it could be a sensitive diagnostic of the formation history of \psr.
The escape speed at this orbital separation is $\lesssim 1.7$\,km\,s$^{-1}$, suggesting a maximum kick of only a few km\,s$^{-1}$, independent of our kick limit derived above.
Since a circular orbit unbinds if more than half its total mass is suddenly lost, keeping the system bound requires that the progenitor's mass at core collapse be $\lesssim4$\,M$_\odot$ (though an eccentric orbit could survive more mass loss).
This could naturally happen if Gaia 6384 was the outer star of a hierarchical triple, where a white dwarf inner binary merged to become \psr \citep[e.g.,][]{2025ApJ...978...47S}.
In any event, the wide orbit means that Gaia 6384 is unlikely to have exchanged significant mass with the progenitor of \psr, and a common envelope would have left a much tighter orbit.
We thus treat \psr as effectively an isolated pulsar today.

\section{Discussion and conclusions}
\label{sec:discussion}
In this work, we have associated the young pulsar \psr with its birth cluster, Kronberger 12, and determined that its transverse kick is $<3.0$\,km\,s$^{-1}$ and its 3D natal kick is $<8.8$\,km\,s$^{-1}$, both at 95\%.
To our knowledge, this is the tightest upper limit on the natal kick of an isolated neutron star.

This measurement shows that isolated neutron stars can be born with very small kicks, even though young isolated pulsars are what typically drive the high-velocity components of published neutron star kick distributions.
Supernova simulations generally predict a total natal kick as the vector sum of the hydrodynamic kick (from asymmetric ejecta) and the neutrino kick (from anisotropic neutrino emission), but do not uniformly agree on the kick speed.
For example, for the same 9.6\,M$_\odot$ iron-core progenitor, \citet{2024ApJ...969...74W} find a total kick of 13\,km\,s$^{-1}$ while \citet{2024Ap&SS.369...80J} find a larger total kick of 60\,km\,s$^{-1}$.
In both cases, neutrinos contribute the majority of the kick, with \citet{2024Ap&SS.369...80J} suggesting there may be a neutrino-driven kick ``floor'' of 10--50\,km\,s$^{-1}$, even for electron-capture supernovae.
Our kick limit for \psr (with the \citet{2026PASP..138l4204S} prior) excludes kicks above 10\,km\,s$^{-1}$ at $\approx97\%$, though it is roughly consistent with the small predicted hydrodynamic kick \citep{2018ApJ...865...61G}.
This suggests that the neutrino emission might have been more symmetric than predicted in these simulations, if \psr formed in such a supernova.

A minimum kick based on ejected mass has also been proposed in other works \citep[e.g.,][]{2016MNRAS.461.3747B}, with \citet{2023MNRAS.522.3972R} finding a minimum speed of $15^{+10}_{-15}$\,km\,s$^{-1}$.
Our limit requires any minimum to be $<8.8$\,km\,s$^{-1}$ (95\%), at least for some neutron stars.

\citet{2020MNRAS.494.3663I} noted \psr as an outlier in their kick distribution, finding that its movement toward the Galactic plane was abnormal, and suggesting either that it was simply born above the plane, or that its magnetic field evolved unusually.
Our association of \psr with Kronberger 12 shows that it was indeed born $\approx140$\,pc above the plane, and that its movement toward the plane is just that of its birth cluster.

If Kronberger 12 is young ($\lesssim41$\,Myr), \psr's tiny kick, in concert with its likely low progenitor mass, is consistent with birth from an electron-capture supernova from an $\approx8\text{--}9.5$\,M$_\odot$ single star.
If it is older, the lack of a tightly-bound companion points instead to the merger of two stars or white dwarfs.

As a single measurement, \psr's small kick does not tell us how common these small kicks are, only that they can occur.
Finding more slowly-kicked pulsars to better constrain the population will require both higher-precision pulsar proper motions and improved optical astrometry to expand our census of open clusters.
Continued VLBI monitoring of radio pulsars will only become more valuable, while better optical astrometry from surveys such as Gaia, Roman, and Rubin in the coming decade will unveil more clusters which may turn out to be pulsar birthplaces.

%% Please use the acknowledgment and contribution environments. This will 
%% be anonomyized when the "anonymous" style option is used. 
\begin{acknowledgments}
We thank Ana Bonaca, Katie Breivik, Shri Kulkarni, Stella Ocker, Kaitlyn Shin, and Josh Simon for helpful discussions.
We also thank the organizers and participants of the Carnegie Observatories Gaia DR4 hackathon and of the 2026 Gaia Relay at the Kavli Institute for Theoretical Physics (KITP). 
GM is supported by the Brinson Foundation through the Brinson Prize Fellowship Program.
CS acknowledges support from the Department of Energy Computational Science Graduate Fellowship, under Award Number DE-SC0026073.
Support for MM was provided by NASA through the NASA Hubble Fellowship grant \#HST-HF2-51560 awarded by the Space Telescope Science Institute, which is operated by the Association of Universities for Research in Astronomy, Inc., for NASA, under contract NAS5-26555.
This research was supported in part by grant NSF PHY-2309135 to the KITP.

We used the large language model Anthropic Claude (Opus 5.5 and 5.6) in the preparation of this work to assist with analysis, interpretation, and manuscript preparation.
The authors retain full responsibility for the contents of the manuscript.

This work has made use of data from the European Space Agency (ESA) mission
{\it Gaia} (\url{https://www.cosmos.esa.int/gaia}), processed by the {\it Gaia}
Data Processing and Analysis Consortium (DPAC,
\url{https://www.cosmos.esa.int/web/gaia/dpac/consortium}). Funding for the DPAC
has been provided by national institutions, in particular the institutions
participating in the {\it Gaia} Multilateral Agreement.

The National Radio Astronomy Observatory is a facility of the National Science Foundation operated under cooperative agreement by Associated Universities, Inc.

Funding for the Sloan Digital Sky Survey V has been provided by the Alfred P. Sloan Foundation, the Heising-Simons Foundation, the National Science Foundation, and the Participating Institutions. SDSS acknowledges support and resources from the Center for High-Performance Computing at the University of Utah. SDSS telescopes are located at Apache Point Observatory, funded by the Astrophysical Research Consortium and operated by New Mexico State University, and at Las Campanas Observatory, operated by the Carnegie Institution for Science. The SDSS web site is \url{www.sdss.org}.

SDSS is managed by the Astrophysical Research Consortium for the Participating Institutions of the SDSS Collaboration, including the Carnegie Institution for Science, Chilean National Time Allocation Committee (CNTAC) ratified researchers, Caltech, the Gotham Participation Group, Harvard University, Heidelberg University, The Flatiron Institute, The Johns Hopkins University, L'Ecole polytechnique f\'{e}d\'{e}rale de Lausanne (EPFL), Leibniz-Institut f\"{u}r Astrophysik Potsdam (AIP), Max-Planck-Institut f\"{u}r Astronomie (MPIA Heidelberg), Max-Planck-Institut f\"{u}r Extraterrestrische Physik (MPE), Nanjing University, National Astronomical Observatories of China (NAOC), New Mexico State University, The Ohio State University, Pennsylvania State University, Smithsonian Astrophysical Observatory, Space Telescope Science Institute (STScI), the Stellar Astrophysics Participation Group, Universidad Nacional Aut\'{o}noma de M\'{e}xico, University of Arizona, University of Colorado Boulder, University of Illinois at Urbana-Champaign, University of Toronto, University of Utah, University of Virginia, Yale University, and Yunnan University.  

Guoshoujing Telescope (the Large Sky Area Multi-Object Fiber Spectroscopic Telescope LAMOST) is a National Major Scientific Project built by the Chinese Academy of Sciences. Funding for the project has been provided by the National Development and Reform Commission. LAMOST is operated and managed by the National Astronomical Observatories, Chinese Academy of Sciences.

The Zwicky Transient Facility is supported by the National Science Foundation and a collaboration including current partners Caltech, IPAC, the Oskar Klein Center at Stockholm University, the University of Maryland, the University of California at Berkeley, the University of Wisconsin at Milwaukee, University of Warwick, Ruhr University, Cornell University, Northwestern University and Drexel University. Operations are conducted by COO, IPAC, and UW.

This research has made use of the NASA/IPAC Infrared Science Archive, which is funded by the National Aeronautics and Space Administration and operated by the California Institute of Technology.

The Pan-STARRS1 Surveys (PS1) and the PS1 public science archive have been made possible through contributions by the Institute for Astronomy, the University of Hawaii, the Pan-STARRS Project Office, the Max-Planck Society and its participating institutes, the Max Planck Institute for Astronomy, Heidelberg and the Max Planck Institute for Extraterrestrial Physics, Garching, The Johns Hopkins University, Durham University, the University of Edinburgh, the Queen's University Belfast, the Harvard-Smithsonian Center for Astrophysics, the Las Cumbres Observatory Global Telescope Network Incorporated, the National Central University of Taiwan, the Space Telescope Science Institute, the National Aeronautics and Space Administration under Grant No. NNX08AR22G issued through the Planetary Science Division of the NASA Science Mission Directorate, the National Science Foundation Grant No. AST–1238877, the University of Maryland, Eotvos Lorand University (ELTE), the Los Alamos National Laboratory, and the Gordon and Betty Moore Foundation.

UKIRT is owned by the University of Hawaii (UH) and operated by the UH Institute for Astronomy; operations are enabled through the cooperation of the East Asian Observatory.
When the data reported here were acquired, UKIRT was operated by the Joint Astronomy Centre on behalf of the Science and Technology Facilities Council of the U.K.
This work is based in part on data obtained as part of the UKIRT Infrared Deep Sky Survey.
The UKIDSS project is defined in \citet{2007MNRAS.379.1599L}.
UKIDSS uses the UKIRT Wide Field Camera \citep[WFCAM;][]{2007A&A...467..777C}.
The photometric system is described in \citet{2006MNRAS.367..454H}, and the calibration is described in \citet{2009MNRAS.394..675H}.
The pipeline processing and science archive are described in \citet{2008MNRAS.384..637H}.

This research has made use of The Spectra Pointer database, operated at Georgia State University, Atlanta, Georgia.
\end{acknowledgments}

\begin{contribution}
%%This section gives authors the space to recognize author contributions. The text inside this environment is NOT counted towards the total word quanta. At a minimum, manuscripts are expected to include this text:

GM conceived of and performed the search and analysis, and wrote most of the text.
ATD, KEB, MM, ALP, and CS provided scientific input and helped edit the text.

%% But authors are expected to provide more specific details, e.g. 
%%
%%SC was responsible for writing and submitting the manuscript.
%%WWM came up with the initial research concept and edited the manuscript.
%%OTS obtained the funding and edited the manuscript.
%%EBF provided the formal analysis and validation. He also edited the manuscript.
%%GEH Supervised the undergraduates, wrote the software and administers the project github and Zenodo repositories.
%%
%% Authors can use the Contributor Role Taxonomy (CRediT) at
%% for ideas on how write a good statement tailored to their needs.

\end{contribution}

\facilities{Gaia, VLBA, LAMOST, Sloan, UKIRT, PS1, PO:1.2m, IRSA}

\software{astropy \citep{2013A&A...558A..33A,2018AJ....156..123A,2022ApJ...935..167A},
          dust\_extinction \citep{2024JOSS....9.7023G},
          healpy \citep{2005ApJ...622..759G, 2019JOSS....4.1298Z},
          matplotlib \citep{2007CSE.....9...90H},
          numpy \citep{2020Natur.585..357H},
          pandas \citep{2010scpy.soft.....M},
          scikit-learn \citep{2011JMLR...12.2825P},
          scipy \citep{2020NaMet..17..261V},
          The Spectra Pointer \citep{way_2026_22901594}
          }

\appendix

\section{Kronberger 12 member stars}
\label{app:members}

Table~\ref{tab:members} lists the first 10 of our 72 Kronberger 12 member stars.
A full version of the table is available on Zenodo at \dataset[doi:10.5281/zenodo.25616772]{https://doi.org/10.5281/zenodo.25616772}.

% generated by paper_tables/members_table.py; do not edit by hand (AASTeX deluxetable*)
\begin{deluxetable*}{lccccccccl}
\tabletypesize{\scriptsize}
\tablecaption{Members of Kronberger 12 ($p>0.5$ within 4\arcmin), sorted by $G$.\label{tab:members}}
\tablehead{\colhead{Gaia DR4 ID} & \colhead{R.A.} & \colhead{Decl.} & \colhead{$G$} & \colhead{$G_{\rm BP}-G_{\rm RP}$} & \colhead{$\varpi$} & \colhead{$\mu_{\alpha*}$} & \colhead{$\mu_{\delta}$} & \colhead{$p$} & \colhead{Notes} \\
 & \colhead{(deg)} & \colhead{(deg)} & \colhead{(mag)} & \colhead{(mag)} & \colhead{(mas)} & \colhead{(mas yr$^{-1}$)} & \colhead{(mas yr$^{-1}$)} & & }
\startdata
3376991158303480960 & 93.584977 & 22.527420 & 14.65 & 0.96 & $0.348\pm0.056$ & $-0.250\pm0.035$ & $-1.238\pm0.027$ & 0.99 & B,S,R \\
3376990879127144704 & 93.525109 & 22.513724 & 15.80 & 1.13 & $0.329\pm0.030$ & $-0.253\pm0.019$ & $-1.202\pm0.015$ & 0.99 &  \\
3376989955711140096 & 93.598460 & 22.500438 & 16.04 & 1.04 & $0.270\pm0.035$ & $-0.243\pm0.021$ & $-1.196\pm0.017$ & 1.00 &  \\
3376990539827408256 & 93.556064 & 22.484563 & 16.09 & 1.20 & $0.327\pm0.034$ & $-0.335\pm0.021$ & $-1.209\pm0.017$ & 1.00 & S \\
3376990539826708352 & 93.561915 & 22.484432 & 16.10 & 1.09 & $0.237\pm0.038$ & $-0.170\pm0.023$ & $-1.323\pm0.018$ & 0.97 &  \\
3376990638608961664 & 93.569250 & 22.497492 & 16.38 & 1.17 & $0.324\pm0.040$ & $-0.307\pm0.025$ & $-1.177\pm0.020$ & 1.00 &  \\
3376990849064348800 & 93.553528 & 22.506770 & 16.74 & 1.39 & $0.304\pm0.050$ & $-0.294\pm0.033$ & $-1.068\pm0.025$ & 0.96 & S \\
3376990574186441088 & 93.576776 & 22.488191 & 16.92 & 1.23 & $0.345\pm0.053$ & $-0.176\pm0.033$ & $-1.188\pm0.026$ & 1.00 &  \\
3376990608546188416 & 93.545463 & 22.490494 & 16.95 & 1.25 & $0.239\pm0.053$ & $-0.238\pm0.033$ & $-1.269\pm0.026$ & 1.00 &  \\
3376990741688183040 & 93.567832 & 22.503691 & 17.02 & 1.43 & $0.346\pm0.059$ & $-0.268\pm0.038$ & $-1.250\pm0.029$ & 1.00 & 
\enddata
\tablecomments{Positions are from Gaia DR4 (ICRS, epoch J2017.5).
Parallaxes have the DR4 tentative parallax bias subtracted, as in the membership fit; for the two sources without one (R and E), we subtract the median bias of sources at the same $G$.
The membership probability is $p$.
B: the B star; S: archival spectrum (Table~\ref{tab:spectra}); C: the star 0.4\arcsec\ from the pulsar; R: parallax and proper motion from the DR4 resolved-pair solution; E: astrometry solved jointly with a close neighbor; X: omitted from Figure~\ref{fig:cmd} (blended with a close neighbor).
Table~\ref{tab:members} is published in its entirety in machine-readable format.
A portion is shown here for guidance regarding its form and content.}
\end{deluxetable*}

\onecolumngrid

\bibliography{psr_j0614}{}
\bibliographystyle{aasjournalv7}


\end{document}